\documentclass[preprint,12pt]{elsarticle}

\usepackage{amssymb}
\usepackage{amsmath}
\usepackage{graphicx}
\usepackage{url}
\usepackage[final]{microtype}
\usepackage{booktabs}
\usepackage{array}
\usepackage{xcolor}
\usepackage{tikz}
\usetikzlibrary{arrows.meta, positioning, fit, backgrounds, calc}

\journal{Computational Materials Science}

\begin{document}

\begin{frontmatter}

\title{UvSiB: a platform for integrated computational exploration of solar-fuel materials}

\author[casus,hzdr]{Hossein Mirhosseini\corref{cor1}}
\ead{h.mirhosseini@hzdr.de}
\author[casus,hzdr]{Jan Kloppenburg}
\author[casus,hzdr]{Aleksei Egorov}
\author[casus,hzdr]{Dang Phuc Vo}
\author[casus,hzdr]{Thomas D. K\"uhne}

\cortext[cor1]{Corresponding author}

\affiliation[casus]{organization={Center for Advanced Systems Understanding (CASUS)},
            addressline={Conrad-Schiedt-Stra{\ss}e 20},
            city={G\"orlitz},
            postcode={02826},
            country={Germany}}

\affiliation[hzdr]{organization={Helmholtz-Zentrum Dresden-Rossendorf (HZDR)},
            addressline={Bautzner Landstra{\ss}e 400},
            city={Dresden},
            postcode={01328},
            country={Germany}}

\begin{abstract}
Computational exploration of solar-fuel materials involves multiple interconnected tasks, including crystal-structure generation, phase-stability analysis, optical screening, surface construction, and adsorption calculations. Implementing these stages as independent scripts complicates data exchange, workflow management, and reproducibility. Here, we present UvSiB, an open-source platform that integrates these tasks into composable workflows with explicit provenance. UvSiB combines interchangeable interfaces for structure generation and machine-learned interatomic potentials with synthesizability assessment and committee-based analysis of how screening predictions depend on the choice of interatomic potential. It provides reusable infrastructure for screening and prioritizing candidate materials for higher-fidelity calculations. We demonstrate its capabilities by screening BiVO$_4$ for the oxygen evolution reaction. 
The three tested interatomic potentials show good agreement with one another in predicting bulk stability and selecting surfaces, but substantially weaker agreement in predicting reaction energetics. Only 2 of the 236 retained oxygen evolution reaction configurations meet all three consistency criteria: the same potential-determining step, an overpotential spread within tolerance, and no geometry-sensitivity warning.
\end{abstract}


\end{frontmatter}

\section{Introduction}
\label{sec:intro}

The discovery of functional materials has traditionally relied on iterative cycles of synthesis, characterization, and experimental optimization, which can be time-consuming and resource-intensive. Computational materials science has complemented this process by enabling the systematic exploration of large chemical and structural spaces. High-throughput density-functional-theory (DFT) calculations and the materials databases built upon them provide access to the predicted structures and properties of thousands of inorganic compounds \cite{materialsproject}. More recently, machine-learning methods have expanded these capabilities by enabling the generation of candidate crystal structures and the rapid prediction of material properties at substantially lower computational cost than DFT calculations \cite{gnome,mattergen,mace2022}. As these approaches continue to advance, a key challenge is to integrate complementary computational methods into coherent, reliable, and reproducible materials-screening workflows.

Materials for solar-fuel production illustrate this challenge particularly well. Since the demonstration of photoelectrochemical water splitting on TiO$_2$ \cite{fujishimahonda,tio2review}, the search for photocatalysts and electrocatalysts that convert solar energy into chemical fuels has remained an active field \cite{greeley2006,seh2017}. A useful light-absorbing photocatalyst or photoelectrode must combine several properties: it must be thermodynamically stable and synthesizable, absorb light with suitably positioned band edges, expose stable surfaces, and bind reaction intermediates with appropriate strength. Computational exploration of such materials is therefore a multistage problem. No single method is efficient or sufficiently reliable for all of these tasks. Practical screening strategies commonly use a hierarchy in which inexpensive methods reduce the candidate set before more costly calculations are applied.

Recent developments have provided efficient tools for individual stages of this hierarchy. Generative and substitution-based approaches can propose inorganic crystal structures \cite{mattergen,gnome,diffcsp}. Machine-learned interatomic potentials (MLIPs) provide rapid estimates of energies and forces for structural relaxation and atomistic sampling \cite{mace2022,mattersim}. Surfaces can be constructed and evaluated with established atomistic libraries, while adsorption energies can be converted into reaction free energies using the computational hydrogen electrode (CHE) framework \cite{che}. Machine-learning models can also provide rapid estimates of electronic properties, allowing expensive DFT calculations to be reserved for selected candidates.

Integrating computational methods into reproducible high-throughput workflows requires well-defined interfaces, consistent structure identifiers, error handling, restart mechanisms, and persistent data storage. Workflow management systems, including AiiDA, FireWorks, and jobflow, provide infrastructure for coordinating tasks, managing dependencies, and recording provenance \cite{aiida2020,aiida2021,fireworks,jobflow}. Materials-specific frameworks, such as atomate2 and Atomic Simulation Recipes (ASR), further facilitate the development of automated computational workflows through reusable calculation procedures~\cite{atomate2,asr}. While these frameworks provide general-purpose infrastructure that can be adapted to complex materials-screening campaigns, implementing a specific screening strategy often requires additional domain-specific development. An integrated, domain-specific platform can address this need by connecting established computational methods through reusable workflows and providing a consistent framework for executing, monitoring, and evaluating successive stages of a screening campaign. The resulting structured datasets can also be shared across research groups and provide a foundation for subsequent data-driven approaches to candidate prioritization.

Here, we introduce UvSiB (from the German \emph{Umwandlung von Sonnenenergie in Brennstoffe}, conversion of solar energy into fuels), an open-source, domain-specific platform for computational screening of materials for photocatalytic and electrocatalytic applications. Implemented as an AiiDA plugin, UvSiB integrates crystal-structure generation, phase-stability analysis, optical screening, surface construction, and adsorption and reaction analysis into a reproducible workflow. Its common execution and data-management layer enables different computational methods to be combined and model-dependent screening decisions to be assessed across bulk, surface, and adsorbate stages. By providing these capabilities, UvSiB lowers the barriers to conducting and extending reproducible screening campaigns. We describe the platform's architecture, screening workflow, and committee-based sensitivity assessments, and demonstrate its capabilities through a BiVO$_4$ case study.

\section{Design objectives}
\label{sec:design}

UvSiB is designed to connect successive stages of computational materials screening while preserving the identity and relationships of candidate structures throughout a campaign. Building on AiiDA's workflow-execution and provenance capabilities, its design addresses four requirements.

First, composability is supported by defining clear inputs and outputs for each computational stage. Structure generation, phase-diagram construction, surface generation, and adsorbate and reaction analysis can be run independently or assembled into larger workflows, while preserving the links between bulk structures, their derived surfaces, and adsorbate configurations.

Second, method interchangeability allows alternative structure generators, MLIPs, and electronic-property models to be selected through configurable workflow interfaces. This makes it possible to compare or substitute methods without redesigning the screening sequence or installing every model-specific dependency in one environment. The same modular design also facilitates future extension: a new model can be connected through an appropriate calculation interface, and a new screening step can be implemented as a workflow stage with defined inputs and outputs, then incorporated into the sequence without requiring unrelated stages to be rewritten.

Third, provenance tracking keeps computational inputs, model choices, intermediate structures, and outputs traceable. Restartability allows interrupted calculations to resume from previously completed stages, reducing unnecessary repetition of potentially expensive computations.

Finally, persistent data management makes structured, queryable results available beyond the records of individual executions. UvSiB provides a relational results database for domain-specific bulk, surface, and adsorbate data, including their parent--child relationships.

MLIPs are central to UvSiB because structural relaxation and atomistic exploration account for a substantial share of the computational workload in high-throughput screening. To support user-selected chemical systems, UvSiB provides access to universal MLIPs that can be used across a broad range of elements and compounds. The platform provides calculation and workflow interfaces for six backends: MACE \cite{mace2022,macefoundation}, UMA \cite{uma,omat24}, MatterSim \cite{mattersim}, uPET \cite{upet}, SevenNet \cite{sevennet}, and GRACE \cite{grace}. The modular calculation interface is designed to make it straightforward to add other MLIPs. Computationally demanding components can be installed in separate environments, which is useful when MLIP and generative-model backends have incompatible dependencies. The potential is exposed as a workflow parameter, so the same procedure can be repeated with alternative models for sensitivity analysis or adaptation to a particular chemical regime.

To assess how predictions depend on the choice of potential, UvSiB can evaluate a committee: a set of alternative interatomic potentials applied to the same candidate structures. Here, committee diagnostics are used in a restricted sense. Each committee member performs single-point calculations on geometries relaxed by the primary model. The spread of their predictions measures sensitivity to model choice. It is not a calibrated confidence interval: models may share training data, architectures, or systematic errors, so agreement does not establish accuracy and disagreement does not bound the error. 

\begin{figure*}[t]
\centering
\includegraphics[width=\linewidth]{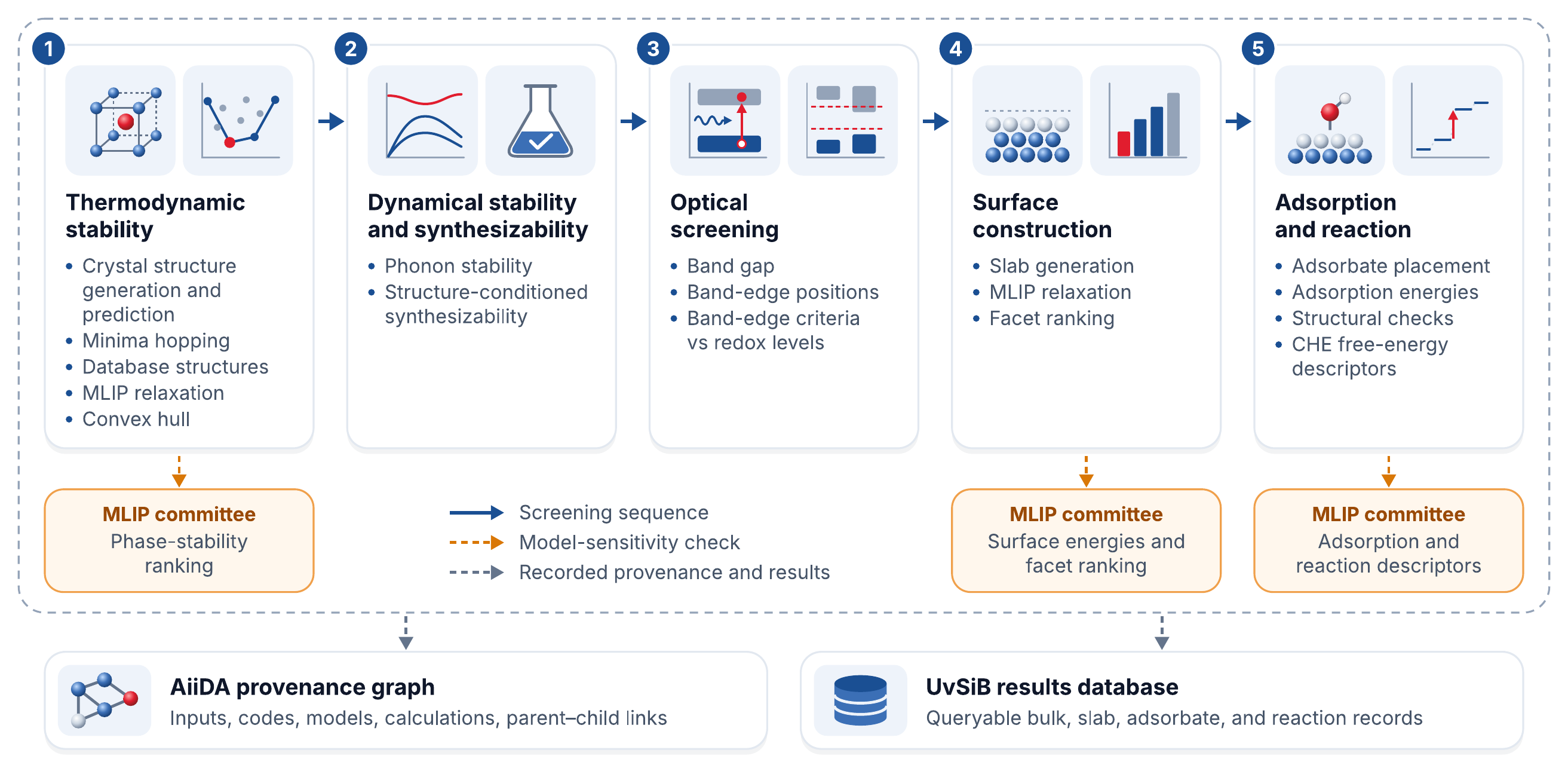}
\caption{UvSiB workflow stages and model-sensitivity checks. Solid arrows show the screening sequence from thermodynamic stability through dynamical stability and synthesizability assessment, optical screening, surface construction, and adsorption and reaction analysis. Orange dashed arrows indicate stages whose outputs are re-evaluated with a committee of MLIPs to assess model sensitivity. Gray dashed arrows indicate recording of workflow provenance in AiiDA and scientific results in the UvSiB results database.}
\label{fig:pipeline}
\end{figure*}

\section{Screening workflows}
\label{sec:pipeline}

The screening workflow comprises five stages: thermodynamic stability, dynamical stability and synthesizability, optical screening, surface construction, and adsorption and reaction analysis (Fig.~\ref{fig:pipeline}).

\subsection{Phase stability}
\label{sec:pd}

The \texttt{PhaseDiagramMLWorkChain} coordinates bulk-structure generation and stability screening for the requested composition and its chemical subsystems. It combines newly generated candidates with structures retrieved from the Materials Project database (MPDB)~\cite{materialsproject}, then evaluates the resulting set of structures with a selected primary MLIP. Structures across the target system and its competing subsystems, together with elemental reference entries, define the machine-learned convex hull used to assess thermodynamic stability through the energy above the hull. The workflow can employ a committee of interatomic potentials to assess the model dependence of stability assignments. Structure-conditioned synthesizability predictions provide complementary advisory information for candidate selection. In addition, a phonon screen tests the dynamical stability of selected bulk candidates using force constants obtained from finite displacements and the resulting phonon spectrum. The selected structures are then passed to subsequent screening stages.

\subsubsection{Bulk-structure generation}
The workflow builds a broad candidate set for the target composition and for the competing phases needed to evaluate phase stability. Existing computationally predicted structures and experimentally observed structures are retrieved from the MPDB for the target composition and all compositions in the multi-element subsystems. Database queries select entries within a configured energy-above-hull window (set to 100~meV per atom).

For a given chemical system, MatterGen~\cite{mattergen} generates crystal structures across the full range of possible compositions. GNoME-based generation can run in parallel as an additional source of candidates~\cite{gnome}. A separate crystal-structure-prediction (CSP) route searches for polymorphs at the exact target composition. It can use DiffCSP, MatterGen's composition-conditioned CSP mode (limited to unit cells of at most 20 atoms), and GNoME-based substitution~\cite{gnome,mattergen,diffcsp}. Candidates are then combined, relaxed with the primary MLIP, and filtered for low energy and structural uniqueness. Up to a specified number of these low-energy candidates are used to initialize minima-hopping searches \cite{minimahopping} to explore nearby energy minima and discover additional polymorphs. Minima-hopping structures are re-relaxed with the same primary model and optimization settings. The initial and newly found candidates are then re-ranked together and stored for phase-diagram analysis.

Before constructing the final convex hull, the workflow also re-optimizes the retrieved MPDB target structures, MPDB competing phases, and available elemental reference structures with the same primary MLIP used for generated candidates. This puts their energies on a consistent model-specific footing instead of mixing database energies from different calculation settings with MLIP energies. The hull is built from the stored entries for the target and its competing chemical systems, with elemental references as endpoints. Candidate polymorphs are compared by their energy above the hull, and structures within 100 meV per atom are retained. At least one target candidate is kept whenever available.

\subsubsection{Sensitivity of phase-stability predictions}
A bulk MLIP committee provides a sensitivity diagnostic for the phase-stability ranking under changes in the energy model. Committee members compute single-point energies, forces, and stress tensors for structures relaxed by the primary model. On the common set of successfully evaluated structures, UvSiB constructs a separate phase diagram for each member and reports model-resolved energies above the hull, signed distances to competing phases, spread, and stability votes. The resulting ``robust'', ``unstable'', or ``uncertain'' classifications are accompanied by a force- and stress-based warning when the fixed primary-model geometry may bias the comparison.

\subsubsection{Dynamical stability from phonons}
\label{sec:phonons}

Thermodynamic stability, as determined from the convex hull, does not necessarily imply that a structure corresponds to a local minimum of the potential-energy surface. Therefore, phonon calculations based on finite-displacement force constants are performed with phonopy \cite{phonopy}. The selected bulk structures are expanded to a supercell, symmetrically inequivalent atomic displacements are evaluated with the chosen MLIP, and the force constants are used to obtain vibrational frequencies on a reciprocal-space mesh. A structure is flagged as dynamically unstable when the spectrum contains modes below a configured negative-frequency tolerance. The screen is advisory: results depend on the supercell, mesh, potential, and numerical force accuracy. Imaginary modes can indicate a real instability or limitations of these approximations. 

\subsubsection{Bulk synthesizability}
\label{sec:synth-uncertainty}

Thermodynamic stability does not by itself establish that a proposed bulk phase can be synthesized. UvSiB supplements phase-diagram screening with a structure-conditioned synthesizability assessment based on the Crystal Synthesis Large Language Model (CSLLM) framework \cite{csllm}. After energy-above-hull selection, the workflow represents each selected relaxed crystal by its symmetry, lattice, and Wyckoff-site information and scores the model's closed-label True/False responses. For each structure, the normalized True-label score and its binary entropy are recorded.

Separate formula-conditioned CSLLM tasks propose a synthesis-method class (solid state, solution, or both) and precursor lists. These predictions are shared by polymorphs of the same composition. Recorded domain and output-quality indicators help interpret these suggestions: precursor checks address elemental consistency rather than balanced reaction stoichiometry or laboratory feasibility. The structure-dependent score can therefore distinguish candidate polymorphs, whereas the method and precursor suggestions cannot.

\subsection{Optical screening}
The \texttt{OpticalScreenWorkChain} provides a rapid estimate of the band gap and absolute band-edge positions. The implementation described here can use a multi-fidelity MEGNet model  \cite{megnetmf} and an ALIGNN-based model~\cite{alignn,tbmbj} for band-gap prediction. The models are pretrained and are therefore used as screening tools rather than as replacements for electronic-structure calculations.

Absolute band-edge positions are estimated using an electronegativity-based relation of the Butler--Ginley type \cite{butlerginley}. The predicted band gap and estimated band edges can then be compared with the redox potentials associated with a target photocatalytic reaction. A candidate satisfying the required conduction- and valence-band alignment passes the corresponding thermodynamic straddle criterion, which is a requirement for unassisted overall water splitting. For a single half-reaction, such as the oxygen evolution reaction (OER) at a photoanode, only the corresponding band edge is required, because the counter-reaction proceeds at a separate electrode and can be assisted by an applied bias.

\subsection{Surface construction}
\label{sec:surf}
\label{sec:surface-uncertainty}

The \texttt{SurfaceBuilderWorkChain} constructs slab models of selected bulk structures. After crystallographic standardization, it enumerates candidate facets and terminations, then relaxes the resulting slabs with the primary MLIP. ASE \cite{ase}, pymatgen \cite{pymatgen}, and spglib \cite{spglib} are used for structure manipulation, slab generation, and symmetry analysis. Each retained slab keeps an identifier linking it to its parent bulk, so calculations batched across structures remain traceable.

To assess sensitivity to the choice of potential, committee members evaluate fixed-geometry single-point energies for each primary-model-relaxed slab and its parent bulk reference. These energies give a model-specific surface energy for each slab. UvSiB summarizes their mean, sample standard deviation, and range, and compares per-model slab rankings, lowest-energy facets, and surface selections. Residual forces on the fixed geometries provide a separate heuristic warning when alternative potentials may favor further relaxation. If the models agree on the ranking and no geometry warning is raised, the result is classified as ``robust''. Otherwise, it is marked ``uncertain'' or ``geometry sensitive''.

\subsection{Adsorption and reaction analysis}
\label{sec:ads}

The \texttt{AdsorbatesWorkChain} places adsorbates on selected surfaces, performs structural relaxation, and evaluates adsorption energies. The number of adsorption sites considered can be reduced by identifying symmetry-equivalent sites before submitting the calculations. The resulting adsorption energies are combined with thermochemical corrections and reaction references using the CHE framework to obtain reaction free-energy diagrams and related catalytic descriptors. Geometric and connectivity-based checks are applied before a relaxed configuration is accepted as the intended adsorbate species. These checks are necessary because numerical convergence and conservation of composition do not ensure that the adsorbate retains its intended structure.

For stored reaction-path candidates, the committee evaluates single-point energies of the relaxed clean slab, adsorbed intermediates, and gas-phase references under each potential. These energies feed the same reaction-specific free-energy and overpotential expression used in the primary adsorption workflow, retaining its thermochemical and CHE corrections. The resulting per-model overpotentials and reaction-step free energies are summarized by mean, sample standard deviation, and range. A candidate is labeled ``robust'' only when committee members agree on the potential-determining step, its overpotential spread meets the configured threshold, and the force-based fixed-geometry check does not indicate disagreement. Otherwise, it is flagged as ``uncertain energetics'' or ``geometry disagreement''.

\section{Installation and execution environment}
\label{sec:repro}

UvSiB is distributed as a Python package requiring Python 3.10 or later. The core package provides workflows, calculation plugins, and interfaces to materials-science libraries. External models with substantial or incompatible dependencies can be installed in separate environments. The repository documents this configuration for optical screening and individual MLIP backends.

A typical installation starts by cloning the repository and installing the package in editable mode:
\begin{verbatim}
git clone https://github.com/uvsibproject/uvsib.git
cd uvsib
python -m venv .venv
source .venv/bin/activate
python -m pip install --upgrade pip
python -m pip install -e .
\end{verbatim}

\section{BiVO$_4$ case study and comparison with literature}
\label{sec:results}

This section demonstrates the integrated workflow for the four-electron OER on BiVO$_4$. The subsections follow the order of the screening pipeline, from bulk stability through lattice dynamics, synthesizability, light harvesting, and surface selection to reaction energetics. SevenNet (checkpoint \texttt{omat24}) is the primary potential used to relax and evaluate the bulk and surface structures. UMA (checkpoint \texttt{omat}) and MACE (checkpoint \texttt{omat\_pbe}) act as committee models. They provide single-point energies, forces, and stresses on the SevenNet-relaxed geometries without further relaxation.

The campaign log records 40 launched calculation processes. These comprise 19 SevenNet, 4 UMA, 4 MACE, 6 MatterGen, and 3 Minima hopping processes, together with one process each for DiffCSP, CSLLM, phonon, and electronic calculations. This count refers to workflow processes rather than individual calculations, because a single process can evaluate many structures. For example, each committee model performed 212 new single-point calculations for the convex hull and evaluated all 236 retained reaction candidates.

\subsection{Bulk stability and committee sensitivity}
\label{sec:stability-sensitivity}

The three model-specific convex hulls are built from a common set of 229 structures. Eight BiVO$_4$ bulk candidates were selected from this set and are labeled B-01 to B-08 in campaign order (Table~\ref{tab:vbio4-bulk}). The candidates originate from four sources. MPDB(exp.) denotes an experimentally observed structure retrieved from the MPDB, and MPDB(stb.) denotes a structure retrieved from the MPDB because it is listed as computationally stable. ``generated'' denotes a structure produced by the MatterGen chemical-system generation route, and ``CSP'' denotes a candidate from the composition-specific crystal-structure-prediction route.
\begin{table}[h]
\centering
\small
\caption{Selected BiVO$_4$ bulk structures from the calculated campaign. $E_{\mathrm{hull}}$ is the SevenNet energy above the convex hull, and the $\pm$ value is the sample standard deviation across SevenNet, UMA, and MACE. Gap entries are the HSE-targeted MEGNet and TBmBJ-targeted ALIGNN predictions. $P_{\mathrm T}$ is the CSLLM synthesizability score.}
\label{tab:vbio4-bulk}
\setlength{\tabcolsep}{3pt}\begin{tabular}{lllcccc}
\toprule
Bulk ID & Source & MP ID & $E_{\mathrm{hull}}$  & \multicolumn{2}{c}{Band gap (eV)} & $P_{\mathrm T}$ \\
 & & & (meV/atom) & MEGNet & ALIGNN & \\
\midrule
B-01 & MPDB(exp.) & mp-aaabfbmg & $0\pm0$  & $3.39$ & $2.94$ & 0.98 \\
B-02 & MPDB(exp.) & mp-aaaabici & $13\pm1$  & $2.92$ & $2.42$ & 0.91 \\
B-03 & MPDB(exp.) & mp-aaabeucm & $23\pm2$  & $3.30$ & $2.83$ & 0.93 \\
B-04 & generated  & -           & $31\pm1$  & $3.33$ & $2.33$ & 0.95 \\
B-05 & generated  & -           & $60\pm4$  & $3.36$ & $2.61$ & 0.94 \\
B-06 & MPDB(stb.) & mp-aaackrae & $61\pm4$  & $3.91$ & $2.67$ & 0.88 \\
B-07 & MPDB(stb.) & mp-aaacktqz & $78\pm3$  & $3.39$ & $2.98$ & 0.91 \\
B-08 & CSP        & -           & $92\pm3$  & $3.09$ & $2.47$ & 0.44 \\
\bottomrule
\end{tabular}
\end{table}

For each model $m$ (SevenNet, UMA, or MACE), the signed distance to the convex hull, $\Delta E_{d,m}$, equals the energy above the hull $E_{\mathrm{hull},m}$ for a structure above the hull. For a structure on the hull, it is the negative energy margin to the next-lowest competitor, which is either a different polymorph of the same composition or a decomposition into other phases. A model gives a stability vote if $E_{\mathrm{hull},m}\leq100$\,meV/atom. The spread, $\sigma(\Delta E_d)$, is defined as the sample standard deviation of the signed distances obtained from the three models, and the bias is the SevenNet signed distance minus the mean of UMA and MACE. The resulting hull-vote label is ``robust'' when all models place the structure within the threshold, ``unstable'' when all place it above the threshold, and ``uncertain'' when the votes differ (Table~\ref{tab:vbio4-stability-sensitivity}).

Because the committee energies, forces, and stresses are evaluated on SevenNet-relaxed structures, these structures are not at the UMA and MACE minima. We estimate how residual forces and cell-shape stress could affect the hull comparison with a harmonic approximation, using an effective force constant $k=10$\,eV/\AA$^2$ and a shear modulus $G=50$\,GPa. The per-atom force and deviatoric-stress contributions for structure $s$ and model $m$ are
\begin{equation}
 \Delta E_{F}(s,m)=\frac{\langle |\mathbf F_i|^2\rangle}{2k},\qquad
 \Delta E_{\sigma}(s,m)=\frac{V_{\rm atom}|\boldsymbol\sigma_{\rm dev}|^2}{4G},\qquad
 \boldsymbol\sigma_{\rm dev}=\boldsymbol\sigma-\frac{\operatorname{tr}\boldsymbol\sigma}{3}\mathbf I.
\end{equation}
Here $\langle|\mathbf F_i|^2\rangle$ is the mean squared atomic force and $V_{\rm atom}$ is the volume per atom. The tensor $\boldsymbol\sigma_{\rm dev}$ is the deviatoric (cell-shape-changing) part of the stress tensor, with $|\boldsymbol\sigma_{\rm dev}|^2=\sum_{ab}\sigma_{\rm dev,ab}^2$, and the conversion $1$\,GPa\,\AA$^3=6.24$\,meV puts the stress term in energy units. For $X\in\{F,\sigma\}$, the correction for model $m$ is $\delta_{X,m}=\Delta E_X(\mathrm{bulk},m)+\sum_jx_j\Delta E_X(j,m)$. The index $j$ runs over the competing phases in the decomposition, with atomic fractions $x_j$. For a structure on the hull, $j$ refers to the next-best competitor. To keep the estimate conservative, we select $m^*=\arg\max_m(\delta_{F,m}+\delta_{\sigma,m})$ and take both correction components from this model. Their sum, $\Delta E_{\rm total}=\delta_{F,m^*}+\delta_{\sigma,m^*}$, is compared with the tolerance $\max[\sigma(\Delta E_d),3.0\,\mathrm{meV/atom}]$. A structure whose $\Delta E_{\rm total}$ exceeds the tolerance is flagged as ``relaxation-sensitive''. This flag is reported separately and does not change the hull-vote label. The harmonic estimate is a heuristic for energy sensitivity. It neither predicts atomic displacements nor replaces a hull recalculated after relaxation.
\begin{table*}[t]
\centering
\scriptsize
\setlength{\tabcolsep}{4pt}
\caption{Bulk stability sensitivity across SevenNet and the UMA and MACE committee models. All energies are given in meV/atom. $E_{\rm hull}$ is the model-resolved energy above the convex hull. $\sigma(\Delta E_d)$ is the sample standard deviation of the signed hull distances, and the bias is the SevenNet signed distance minus the mean of UMA and MACE. $\delta_{F,m^*}$ and $\delta_{\sigma,m^*}$ are the combined candidate-plus-competitor force- and stress-related relaxation corrections, evaluated with the committee model $m^*$ that gives the largest total correction. The total correction $\Delta E_{\rm total}=\delta_{F,m^*}+\delta_{\sigma,m^*}$ is compared with the limit $\max[\sigma(\Delta E_d),3.0\,\mathrm{meV/atom}]$. Totals are calculated before rounding and may therefore differ from the sum of the displayed components. The label ``robust'' denotes committee-consistent hull-threshold votes, and the correction test is reported separately.}
\label{tab:vbio4-stability-sensitivity}
\begin{tabular}{lrrrrrcrrcl}
\toprule
Bulk ID & \multicolumn{3}{c}{$E_{\rm hull}$} & $\sigma(\Delta E_d)$ & Bias & Votes & $\delta_{F,m^*}$ & $\delta_{\sigma,m^*}$ & $\Delta E_{\rm total}$/limit & Label \\
\cmidrule(lr){2-4}
 & SevenNet & UMA & MACE & & & & & & & \\
\midrule
B-01 & 0.0 & 0.0 & 0.1 & 0.1 & $-0.1$ & 3/3 & 0.2 & 0.0 & 0.2/3.0 & robust \\
B-02 & 13.4 & 16.3 & 15.1 & 1.4 & $-2.3$ & 3/3 & 0.1 & 0.0 & 0.2/3.0 & robust \\
B-03 & 23.2 & 21.1 & 19.9 & 1.7 & $+2.7$ & 3/3 & 0.4 & 0.0 & 0.4/3.0 & robust \\
B-04 & 30.7 & 31.6 & 31.9 & 0.6 & $-1.0$ & 3/3 & 0.3 & 0.4 & 0.6/3.0 & robust \\
B-05 & 60.0 & 66.1 & 68.6 & 4.4 & $-7.3$ & 3/3 & 0.1 & 0.4 & 0.5/4.4 & robust \\
B-06 & 60.6 & 60.4 & 54.3 & 3.6 & $+3.2$ & 3/3 & 0.2 & 0.1 & 0.3/3.6 & robust \\
B-07 & 78.0 & 74.1 & 72.9 & 2.7 & $+4.5$ & 3/3 & 0.6 & 0.0 & 0.6/3.0 & robust \\
B-08 & 91.9 & 97.0 & 92.2 & 2.8 & $-2.7$ & 3/3 & 1.0 & 0.0 & 1.0/3.0 & robust \\
\bottomrule
\end{tabular}
\end{table*}

All eight candidates receive 3/3 hull-stability votes and are therefore committee-consistent. Their SevenNet energies above the hull range from 0 to 92\,meV/atom. The differences between the three models are at most approximately 9\,meV/atom for any candidate, with the largest difference for B-05, and the absolute bias of SevenNet reaches 7.3\,meV/atom. The estimated relaxation corrections are at most 1.0\,meV/atom and remain well below the tolerances of 3.0--4.4\,meV/atom, so no candidate is flagged as relaxation-sensitive.

\subsection{Lattice dynamics}
\label{sec:phonon-results}
SevenNet phonon calculations with the finite-displacement method were performed for the two generated candidates and the CSP candidate (Table~\ref{tab:vbio4-phonons}). Phonon calculations were not performed for the five MPDB structures. Phonons were sampled on a $20\times20\times20$ reciprocal-space mesh covering the Brillouin zone, with the zone-center $\Gamma$ point excluded. A mode below $-0.1$\,THz counts as imaginary, and imaginary frequencies are reported as negative numbers.

All three candidates show imaginary modes in the SevenNet calculations using finite supercells, indicating possible dynamical instabilities. The lowest frequency is $-2.64$\,THz for B-04 and $-2.38$\,THz for B-08, compared with $-0.57$\,THz for B-05. Imaginary branches occur at 1055 of 2000 symmetry-irreducible q-points (wavevectors grouped by crystal symmetry) for B-04, at 3774 of 4000 for B-08, and at 62 of 4000 for B-05. These counts are not weighted by q-point multiplicity and therefore do not give the fraction of the Brillouin zone affected. They nevertheless indicate that imaginary modes are widespread on the sampled mesh for \mbox{B-04 and B-08 and occur at only a few q-points for B-05}.

Several approximations limit the interpretation of these modes. The supercells were chosen to be at least 8\,\AA{} along each axis, and force constants beyond half the supercell are neglected. Given these supercell sizes and the absence of DFT phonon calculations, some of the imaginary modes may be artifacts arising from the supercell size or the potential. The phonon screen is advisory, and no candidate was removed on this basis.

\begin{table}[t]
\centering
\footnotesize
\caption{SevenNet phonon screen for the bulk candidates that were not taken from the MPDB. $\nu_{\min}$ is the lowest phonon frequency and negative values denote imaginary frequencies. The ``q-points with imaginary modes'' column reports the number of irreducible q-points with at least one branch below $-0.1$\,THz, out of the total number of irreducible q-points and without symmetry weights. The supercell column gives the diagonal supercell and its number of atoms.}
\label{tab:vbio4-phonons}
\setlength{\tabcolsep}{4pt}
\begin{tabular}{lllcc}
\toprule
Bulk ID & Source & $\nu_{\min}$ & q-points with & Supercell \\
 & & (THz) & imaginary modes & (atoms) \\
\midrule
B-04 & generated &  $-2.64$ & 1055/2000 & $2\times2\times2$ (96) \\
B-05 & generated &  $-0.57$ & 62/4000  &  $2\times2\times2$ (96) \\
B-08 & CSP       & $-2.38$ & 3774/4000 &  $2\times2\times1$ (72) \\
\bottomrule
\end{tabular}
\end{table} 

\subsection{Synthesizability}
\label{sec:synth-results}
For each candidate, CSLLM returns a normalized True-label score $P_{\mathrm{T}}$. Its binary entropy,
\begin{equation}
 H=-P_{\mathrm{T}}\log_2 P_{\mathrm{T}}-(1-P_{\mathrm{T}})\log_2(1-P_{\mathrm{T}}),
 \label{eq:synth-entropy}
\end{equation}
measures how decisive the score is, from 0 bits for a confident answer to 1 bit for a coin flip.
With the default thresholds, a candidate is labeled ``uncertain'' if its entropy exceeds 0.8 bits. Otherwise, it is labeled ``synthesizable'' if $P_{\mathrm T}\geq 0.5$ and ``not synthesizable'' if $P_{\mathrm T}<0.5$. These labels are advisory and do not filter candidates from subsequent workflow stages.

The structure-conditioned CSLLM scores classify seven of the eight candidates as synthesizable, with scores between 0.88 and 0.98 (Table~\ref{tab:vbio4-bulk}). The CSP candidate B-08 receives a score of 0.44, which corresponds to $H=0.99$\,bits and therefore an ``uncertain'' label. CSLLM uses experimentally reported structures from the Inorganic Crystal Structure Database (ICSD)~\cite{icsd2019} as positive training examples \cite{csllm}. The three MPDB(exp.) structures are experimentally known polymorphs and may be included in, or closely related to, this training set. Their scores are therefore not independent predictions. At the composition level, CSLLM favors the solid-state route ($P=0.92$) over the solution route ($P=0.08$). Because the method and precursor predictions depend only on composition, they do not distinguish polymorphs and serve only as advisory information.

\subsection{Light harvesting and model-resolved band-edge alignment}
\begin{figure*}[t]
\centering
\includegraphics[width=\linewidth]{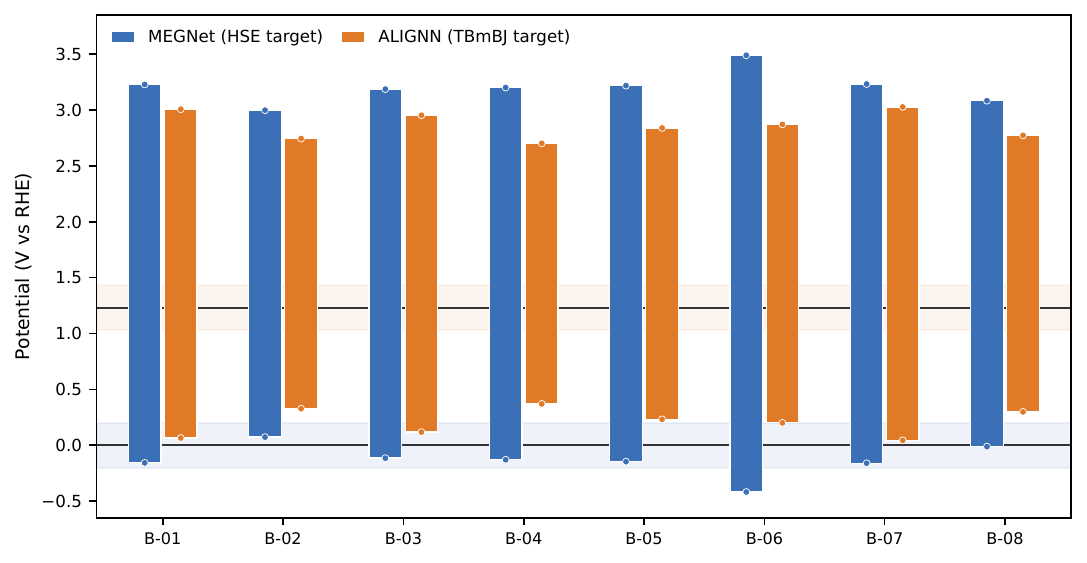}
\caption{Model-specific estimated band edges (V vs RHE at pH~0, with more reducing potentials at the bottom) for all eight BiVO$_4$ candidates. Each bar extends from $E_{\rm CB}$ at the bottom to $E_{\rm VB}$ at the top. Blue bars show MEGNet (HSE target), and orange bars show ALIGNN (TBmBJ target). Horizontal lines mark H$^+$/H$_2$ and O$_2$/H$_2$O, and shaded bands show the required 0.20\,V margins. Labels give the bulk IDs listed in Table~\ref{tab:vbio4-bulk}. The empirical estimates carry an uncertainty of 0.3--0.5\,V.}
\label{fig:bivo4-edges}
\end{figure*}

Light harvesting is assessed with two pretrained band-gap models. The \texttt{megnet\_mfi} model targets the Heyd--Scuseria--Ernzerhof (HSE06) gap \cite{hse,hse06}, and the \texttt{alignn\_mbj} model targets the Tran--Blaha modified Becke--Johnson (TBmBJ) gap \cite{tbmbj}. Because the two models target different levels of electronic-structure theory, their outputs are evaluated separately rather than averaged. Band edges are estimated with the empirical Butler--Ginley/Mulliken relation from the composition-dependent Mulliken electronegativity $\chi$ and the reference energy $E_e=4.5$\,eV, the approximate energy of the standard hydrogen electrode (SHE) relative to vacuum. This relation gives potentials versus SHE. The calculations assume pH~0, where the SHE and the reversible hydrogen electrode (RHE) scales coincide, so no pH conversion is applied. Expressed in volts versus RHE at pH~0, the conduction- and valence-band edges are
\begin{equation}
 E_{\rm CB}=\chi-E_e-\frac{E_g}{2},\qquad E_{\rm VB}=E_{\rm CB}+E_g,
\end{equation}
where $E_g$ is the gap predicted by each model. A candidate straddles the redox window if the reduction margin $U_{\rm red}-E_{\rm CB}$ and the oxidation margin $E_{\rm VB}-U_{\rm ox}$ are both at least 0.20\,V, with $U_{\rm red}=0$\,V (H$^+$/H$_2$) and $U_{\rm ox}=1.23$\,V (O$_2$/H$_2$O) versus RHE. Because $\chi$ depends only on composition, all candidates share the same band-edge midpoint and differ only through their predicted gaps (Fig.~\ref{fig:bivo4-edges}).

For the OER half-reaction at a photoanode, all eight candidates satisfy the oxidation margin in both models, with predicted valence-band edges between 2.70 and 3.49\,V versus RHE. The full straddle, in contrast, depends on the gap model. MEGNet conduction-band edges range from $-0.42$ to $+0.07$\,V, whereas ALIGNN edges range from $+0.04$ to $+0.37$\,V. ALIGNN therefore predicts no full straddle. With MEGNet, only the MPDB(stb.) candidate B-06 meets both margins. No candidate straddles the redox window in both models. This difference follows from the separate HSE- and TBmBJ-targeted gaps. It highlights the uncertainty of empirical band-edge screening and does not establish photocatalytic feasibility.

\subsection{Surface selection}
A facet is a crystallographic surface orientation indexed by Miller indices $(hkl)$, and each distinct slab termination is counted as one surface candidate. For a symmetric, stoichiometric slab with two equivalent surfaces, the surface energy predicted by model $m$ is
\begin{equation}
\gamma_m=(E_{\mathrm{slab},m}-N\epsilon_{\mathrm{bulk},m})/(2A),    
\end{equation}
where $E_{\mathrm{slab},m}$ is the slab energy, $N$ is the number of slab atoms, $\epsilon_{\mathrm{bulk},m}$ is the parent-bulk energy per atom, and $A$ is the surface area. The surface candidates of each parent structure are then ranked by $\gamma_m$, with lower values indicating more favorable surfaces among the slabs sampled.

The models agree on the lowest-energy termination for four of the five BiVO$_4$ parent structures. The exception is B-04, whose two lowest-energy terminations of the same $(2\,0\,1)$ facet are nearly degenerate and swap order under UMA. For each parent structure, the cross-model surface-energy range (maximum minus minimum across the three models) lies between 0.0037 and 0.0144\,eV/\AA$^2$ (0.06--0.23\,J/m$^2$). These comparisons are limited to the sampled slabs, which may not include all relevant facets and terminations. Because the exposed facet can strongly affect the photocatalytic water-splitting performance of BiVO$_4$ \cite{lardhi2020}, this limitation also affects the interpretation of the reaction screen.

\subsection{Reaction energetics}

For each fixed adsorption configuration, the three models evaluate the same four-electron OER expression within the CHE approach, with common thermochemical corrections and reference conventions. 
The CHE approach estimates proton--electron transfer free energies using molecular reference states, without explicitly calculating solvated protons and electrons. The overpotential $\eta$ is the additional potential required to make all four reaction steps downhill,
\begin{equation}
 \eta=\frac{\max_i\Delta G_i}{e}-1.23\,\mathrm{V},
 \label{eq:eta}
\end{equation}
where $\Delta G_i$ is the free-energy change of OER step $i$ at zero applied potential. The potential-determining step (PDS) is the step with the largest uphill free-energy change, and the spread $\sigma_\eta$ is the sample standard deviation of $\eta$ across SevenNet, UMA, and MACE.

As for the bulk structures, the committee models evaluate SevenNet geometries rather than their own minima. Geometry sensitivity is therefore estimated from the residual forces on these fixed structures, excluding fixed atoms and slab stress. With $k=10$\,eV/\AA$^2$, the conservative surface and reaction estimates are
\begin{align}
 \delta\gamma_m&=\frac{\sum_{i\in\mathrm{slab}}|\mathbf F_i|^2/(2k)
 +N_{\rm slab}\langle|\mathbf F|^2\rangle_{\rm bulk}/(2k)}{2A},\\
 \delta\eta_m&=\frac{1}{e}\max_i\sum_s\left|\frac{\partial\Delta G_i}{\partial E_s}\right|
 \frac{\sum_{j\in s}|\mathbf F_j|^2}{2k}.
\end{align}
Here $s$ indexes the species of a reaction configuration (the clean slab, the adsorbed intermediates, and the gas references per molecule), $E_s$ is the energy of species $s$, and $i$ indexes an OER step. A geometry-sensitivity warning is assigned when $\max_m\delta\gamma_m>\max(\sigma_\gamma,0.0020\,\mathrm{eV}/\text{\AA}^2)$ or $\max_m\delta\eta_m>\max(\sigma_\eta,0.05\,\mathrm V)$, where $\sigma_\gamma$ and $\sigma_\eta$ are the committee sample standard deviations of the surface energy and the overpotential. These single-force-constant harmonic heuristics indicate where the fixed geometry may matter. They are not committee-model relaxation energies and are reported separately from the energy spread. A reaction configuration is labeled ``robust'' (committee-consistent) only if all three models give the same PDS, $\sigma_\eta\leq0.10$\,V, and no geometry-sensitivity warning is raised.

The screen retains 236 reaction configurations with predicted overpotential $\eta\leq2.0$\,V. Table~\ref{tab:vbio4-eta} lists the model-resolved overpotentials for the configuration that SevenNet selects for each parent. The lowest parent-level SevenNet value is 0.63\,V for B-03. UMA and MACE give 0.74 and 0.61\,V for the same configuration, which yields $\sigma_\eta=0.071$\,V. The committee models select the same best configuration as SevenNet for B-01 and B-03. For B-04 and B-05, they prefer a different configuration on the same facet, with minimum overpotentials of 0.70--0.79\,V.

Only 2 of the 236 configurations meet all three committee-consistency criteria. The configurations for B-01, B-03, and B-05 carry a geometry-sensitivity warning, and the spread for B-04 exceeds the 0.10\,V limit. 
\begin{table}[ht]
\centering
\small
\caption{Model-resolved overpotentials (V) for each parent's lowest-overpotential SevenNet configuration, evaluated at fixed SevenNet geometries. The reported $\sigma_\eta$ is the sample standard deviation across the three models. The last column indicates whether the lowest-overpotential configuration of each committee model is the same (facet, site, and coverage) as that of SevenNet.}
\label{tab:vbio4-eta}
\begin{tabular}{lrrrrl}
\toprule
Bulk ID & SevenNet & UMA & MACE & $\sigma_\eta$ & Best candidate agrees \\
\midrule
B-01 & 1.05 & 1.12 & 1.05 & 0.042 & yes \\
B-03 & 0.63 & 0.74 & 0.61 & 0.071 & yes \\
B-04 & 0.74 & 0.88 & 0.95 & 0.109 & no \\
B-05 & 0.78 & 0.75 & 0.82 & 0.035 & no \\
\bottomrule
\end{tabular}
\end{table}

\begin{figure}[!htbp]
\centering
\includegraphics[width=0.45\linewidth]{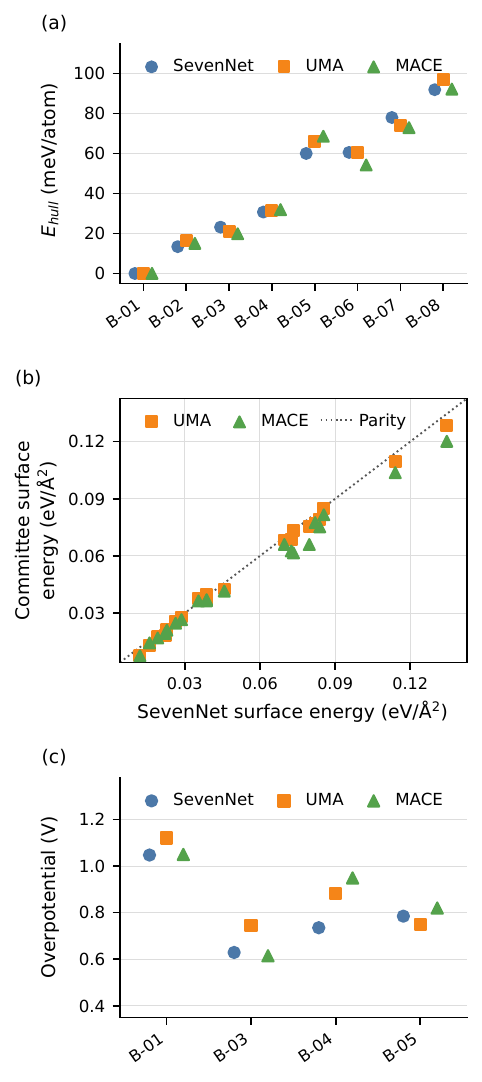}
\caption{Committee sensitivity at the bulk, surface, and adsorption levels, evaluated through single-point calculations at fixed SevenNet geometries. (a) Model-specific energies above the convex hull for the eight bulk candidates. (b) Surface energies of the 20 retained slabs from UMA and MACE against SevenNet. The line marks parity. (c) OER overpotentials for each parent's lowest-overpotential SevenNet configuration (Table~\ref{tab:vbio4-eta}).}
\label{fig:bivo4-committee}
\end{figure}

\begin{figure}[!htbp]
\centering
\includegraphics[width=0.72\linewidth]{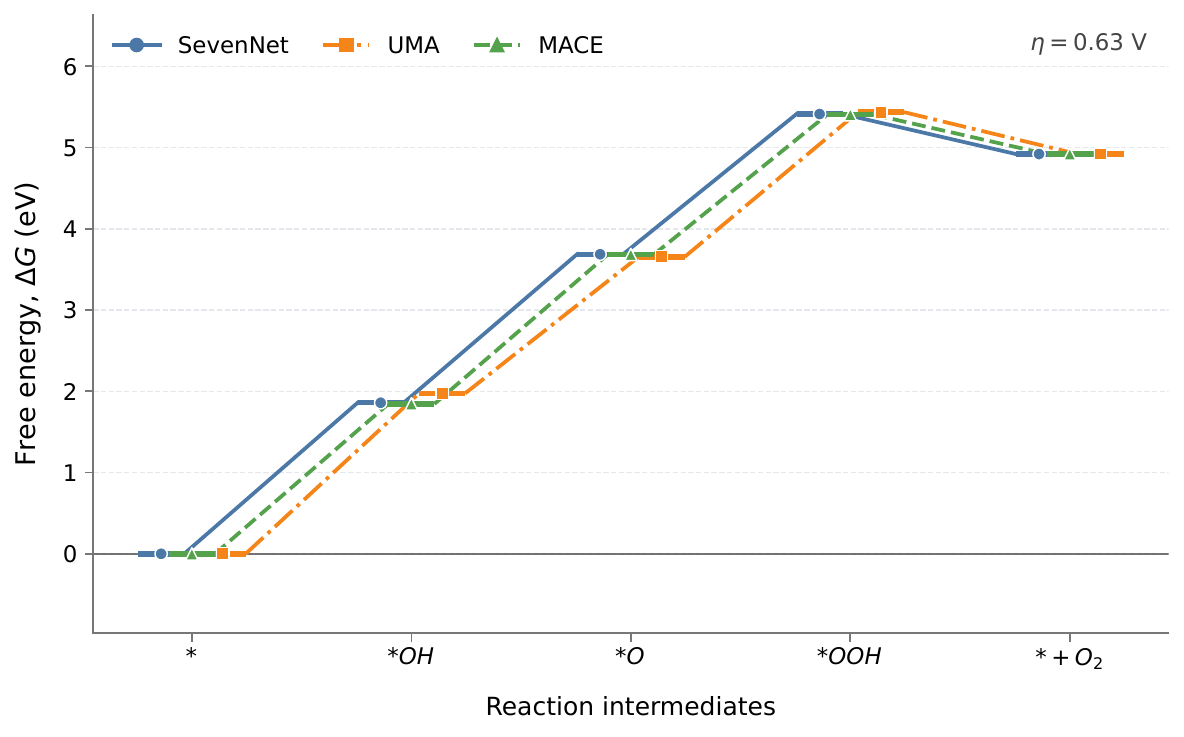}
\caption{OER free-energy diagram at 0\,V vs RHE for the lowest-overpotential SevenNet configuration. The configuration lies on the $(0\,1\,0)$ facet of B-03, at a hollow adsorption site with 1/4\,ML coverage in a $2\times2$ surface cell. Horizontal bars show the cumulative free energies of the reaction intermediates. Connecting lines indicate the free-energy changes between successive intermediates.}
\label{fig:bivo4-fed}
\end{figure}

\subsection{Committee sensitivity}
Figure~\ref{fig:bivo4-committee} summarizes the committee comparison at the three workflow levels. The model-resolved energies above the hull differ by at most about 9\,meV/atom for any structure. The surface energies of all 20 slabs lie close to the parity line, with the UMA and MACE values generally slightly lower than the corresponding SevenNet values. The predicted overpotentials for the four parent-level configurations differ by up to 0.21\,V across models. Figure~\ref{fig:bivo4-fed} shows the free-energy diagram of the lowest-overpotential SevenNet configuration, on the $(0\,1\,0)$ facet of B-03. All three models identify $^*\rightarrow{}^*$OH as the potential-determining step and give similar free-energy steps. The geometry diagnostic nevertheless flags residual adsorbate forces for this configuration, so it does not qualify as committee-consistent.

\subsection{Comparison with literature for selected BiVO$_4$ polymorphs}
\label{sec:literature}

Three experimentally reported polymorphs appear in Table~\ref{tab:vbio4-bulk}: zircon-type BiVO$_4$ ($I4_1/amd$, B-01, mp-aaabfbmg), tetragonal scheelite ($I4_1/a$, B-02, mp-aaaabici), and orthorhombic pucherite ($Pbcn$, B-03, mp-aaabeucm). Neither of the two monoclinic MPDB(stb.) candidates ($C2$ and $C2/c$) corresponds to monoclinic scheelite, the stable phase at ambient conditions and the one commonly used in BiVO$_4$ photoanodes \cite{tokunaga2001,park2013,liu2022}.

\textit{Relative stability.} Calorimetry places zircon-type BiVO$_4$ about 15\,kJ/mol (26\,meV/atom) above tetragonal scheelite in enthalpy \cite{nagabhushana2015}. The Materials Project entries give the same ordering but a smaller separation: tetragonal scheelite is on the calculated hull, and zircon-type BiVO$_4$ lies 3\,meV/atom above it \cite{materialsproject}. All three MLIPs reverse this ordering on the SevenNet-relaxed geometries: zircon-type BiVO$_4$ lies within 0.1\,meV/atom of each model's hull, whereas tetragonal scheelite lies 13--16\,meV/atom above it. Thus, all three models retain both polymorphs within the 100\,meV/atom screening window, but none reproduces their relative ordering. For pucherite, the SevenNet and Materials Project energies above the hull are numerically close (23 and 24\,meV/atom, respectively).

\textit{Band gaps and band edges.} The measured optical gap is about 2.9\,eV for zircon-type BiVO$_4$ and about 2.4\,eV for monoclinic scheelite \cite{kudo1999}. Tetragonal scheelite is reported to have a gap similar to that of monoclinic scheelite \cite{tokunaga2001}. Both models reproduce the qualitative trend of a larger gap for zircon-type BiVO$_4$ than for tetragonal scheelite: MEGNet predicts 3.39 versus 2.92\,eV, and ALIGNN predicts 2.94 versus 2.42\,eV. For zircon-type BiVO$_4$, the ALIGNN prediction is numerically closer to the experimentally measured optical gap. For tetragonal scheelite, the empirical conduction- and valence-band edges at pH~0 are $+0.07$ and $+3.00$\,V versus RHE using the MEGNet gap, and $+0.33$ and $+2.74$\,V using the ALIGNN gap. The corresponding literature values for BiVO$_4$ photoanodes are near 0 and $+2.4$\,V versus RHE \cite{park2013}.

\section{Discussion}
\label{sec:discussion}

UvSiB complements AiiDA's execution and provenance infrastructure by defining the scientific dependencies between crystal generation, bulk stability, optical screening, surface construction, and reaction analysis. Its contribution relative to individual generators, atomistic libraries, and pretrained property models is the integration of these methods while preserving candidate identity and explicit model choices throughout the workflow.

The BiVO$_4$ campaign illustrates the importance of complementary diagnostics in interpreting screening results. The three MLIPs show good agreement in predicting bulk stability and selecting surfaces, but substantially weaker agreement in predicting reaction energetics. Of the 236 reaction configurations, only 2 satisfy the PDS, overpotential-spread, and geometry criteria. Both lie on the $(2\,0\,1)$ facet of B-04 and have SevenNet overpotentials of 1.67 and 1.71\,V. However, B-04 has an imaginary phonon mode at $-2.64$\,THz, while the lowest-overpotential configuration (0.63\,V) on B-03 is flagged by residual adsorbate forces. Parent-level overpotentials also differ by up to 0.21\,V between models. Moreover, all three MLIPs predict a zircon--scheelite stability order opposite to calorimetry and Materials Project data, demonstrating that model consensus does not guarantee accuracy. Both band-gap models reproduce the experimental ordering, with ALIGNN closer to the measured gap of zircon-type BiVO$_4$. Together, these results highlight the complementary roles of energetic, structural, and optical diagnostics in prioritizing candidates for higher-fidelity calculations, rather than providing validation of catalytic activity or phase stability.

The reliability of a UvSiB screening campaign is limited by the accuracy and applicability of its structure generators, MLIPs, and property models. Optical screening relies on pretrained bulk-property models and empirical band-edge estimates rather than explicit DFT calculations. It does not resolve effects associated with defects, interfaces, excitons, or surface dipoles. 

Future work will focus on developing reproducible demonstration campaigns and benchmarks and improving user-facing interfaces. In particular, a public web interface to UvSiB is planned, through which users can submit a query for a given chemical system and target reaction and obtain the resulting screening campaign without installing or operating the workflow infrastructure themselves.

\section{Conclusions}
\label{sec:conclusions}

UvSiB provides an integrated, provenance-aware framework for computational screening of candidate catalytic materials. It connects bulk-structure generation, thermodynamic and dynamical stability assessment, synthesizability screening, optical screening, surface construction, and adsorption analysis through modular  workflows and persistent scientific records. The BiVO$_4$ OER case study comprises 8 bulk structures (5 structures from the Materials Project, 2 generated candidates, and 1 CSP candidate) and 236 reaction configurations. The screening results reveal good agreement among the MLIPs for bulk stability and surface selection, but substantially weaker agreement for reaction energetics.

\section*{Acknowledgments}
The authors acknowledge funding from the European Union’s Just Transition Fund (JTF), administered by the Sächsische Aufbaubank (SAB), through the InfraProNet Research 2021–2027 program. The authors gratefully acknowledge the computing time provided on the high-performance computing cluster RoSI (Rossendorf Supercomputing Infrastructure) at the Helmholtz-Zentrum Dresden-Rossendorf (HZDR). 

\section*{Data availability}
Because UvSiB is under active development, software versions and interfaces may change between releases. The raw data for the BiVO$_4$ case study are available at \url{https://doi.org/10.14278/rodare.5164}.

\end{document}